\documentclass[12pt,preprint]{aastex701}

\usepackage{graphicx}
\usepackage{rotating}

\shorttitle{}
\shortauthors{Nesvorn\'y et al.}

\begin{document}
\baselineskip 19.pt

\title{The Land of Confusion: A Missing Record of Asteroid Breakups}
\author{David Nesvorn\'y}
\affiliation{Solar System Science \& Exploration Division, Southwest Research Institute, 1301 Walnut St., Suite 400,  
Boulder, CO 80302, USA}
\email{david.nesvorny@swri.org}
\author{William F. Bottke}
\affiliation{Solar System Science \& Exploration Division, Southwest Research Institute, 1301 Walnut St., Suite 400,  
Boulder, CO 80302, USA}
\email{bottke@boulder.swri.edu}
\author{David Vokrouhlick\'y}
\affiliation{Institute of Astronomy, Charles University, V Hole\v{s}ovi\v{c}k\'ach 2, CZ–18000 Prague 8, Czech Republic}
\email{vokrouhl@cesnet.cz}

\begin{abstract}
A collisional family is a collection of sizable asteroid fragments produced by a large-scale collision between asteroids. 
Prior works cataloged 335 notable collisional families in the main asteroid belt. This record is known to be incomplete 
because members of small families are subject to Yarkovsky drift, disperse over time, and eventually become indistinguishable 
from the background population (unless a family formed less than 10~Myr ago).
Here we show that overlapping secular resonances, 
mainly $g-2g_6+g_5$ and $g-2g_6+g_7$, where $g$ is the apsidal precession frequency of an asteroid and $g_j$ are the apsidal 
precession frequencies of planets, prevent an accurate determination of {\it proper} eccentricity for orbits with semimajor 
axes $2.5 < a < 2.7$ au and orbital inclinations $i \lesssim 10^\circ$ (hereafter the ``Land of Confusion'' or LoC). 
This limits our ability to identify asteroid breakups in this region. Thus far, only three families, those associated with 
(18777) Hobson, (103022) 1999 XU109, and (267333) 2001 UZ193, have been identified there.  All three are younger than 3 Myr. 
Here we investigate the effect of secular resonances on synthetic and observed families. By scaling from the number of 
asteroid families found elsewhere in the middle main belt, we estimate that $\sim 18$ asteroid 
families should have formed in the LoC region. Moreover, because the LoC lies adjacent to Jupiter's 3:1 mean motion resonance, 
it may be an underappreciated source of meteorites reaching Earth.
\end{abstract}

\section{Introduction}

\begin{figure}
\epsscale{0.8}
\plotone{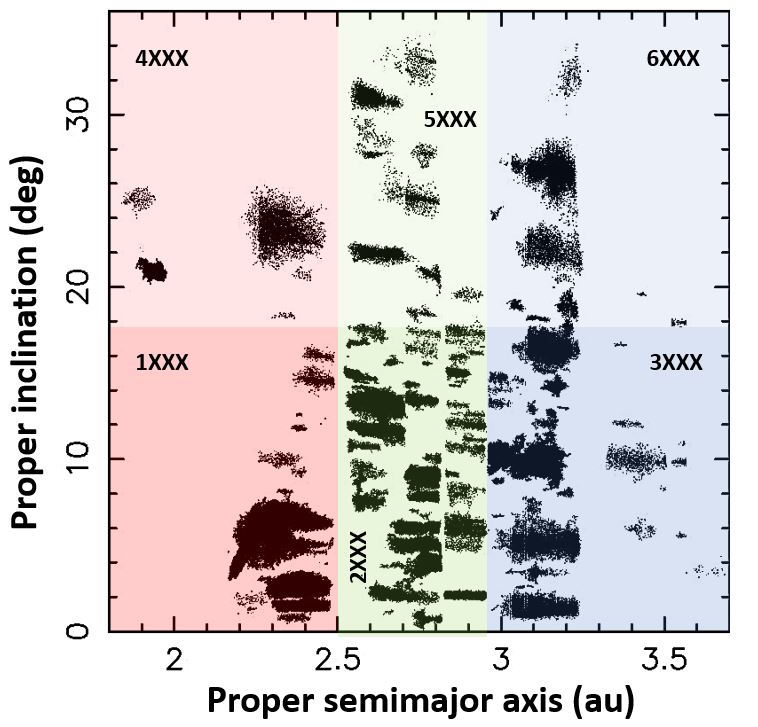}
\caption{The 335 collisional families reported by Nesvorn\'y (2026). The main belt is divided into the inner belt 
($a_{\rm P}<2.5$ au; red), middle belt ($2.5<a_{\rm P}<2.82$ au; green) and outer belt ($a_{\rm P}>2.82$ au; blue).
The upper part of the belt, with $i_{\rm P}>17.5^\circ$ is highlighted using lighter colors. The black dots indicate
members of the identified families. The labels indicate the proposed Family Identification Number (FIN) designations 
of families in the different main belt regions. See Nesvorn\'y (2026) for details.}
\label{fam}
\end{figure}

Previous work produced a uniform catalog of asteroid families that can serve as a baseline for future studies 
with data from the V. Rubin Observatory (Nesvorn\'y 2026, Kurlander et al. 2025).\footnote{The catalog and membership 
files for individual families are available for download from \texttt{https://www.boulder.swri.edu/\~{}davidn/Proper25}.} 
The asteroid families were collected from three publications (Nesvorn\'y et al. 2015, 2024, 2026; hereafter
P1, P2 and P3; also see Novakovi\'c et al. 2022). P1 was a synthesis of asteroid families discovered prior to 2015. This work 
provided a thorough description of various methods used to identify asteroid families and establish their statistical significance. 
P2 was a major update of P1 where the proper orbital elements were computed for 1.25 million main belt asteroids. This 
effort confirmed many families discovered between 2015 and 2024 (see P2 and P3 for references; Novakovi\'c et al. 
2022), and resulted in finding 136 new families. P3 used the proper element catalog from P2 to characterize young 
asteroid families (formation age $t_{\rm age}<10$ Myr), including 40 previously known families and 63 newly identified ones. 
All young families were tested in P3 for past orbital convergence to establish their formation ages. Combining the results of 
P1, P2 and P3, Table 1 in Nesvorn\'y (2026) reported a complete census of asteroid families: 335 main belt families 
in total (Fig.~\ref{fam}).\footnote{Additional collisional families were identified among Hildas and Jupiter Trojans
(Vokrouhlick\'y et al. 2024, 2025).}   

Each family's membership was defined with the Hierarchical Clustering Method (HCM; Zappal\`a et al. 1990). The HCM 
computes the distance $d$ between neighbor orbits in proper element space and links family members together with segment 
lengths $d<d_{\rm cut}$, where the units of $d_{\rm cut}$ are m/s (see P1 for a detailed description). Most known families are 
identified with $d_{\rm cut}<100$ m/s (Table 1 in Nesvorn\'y 2026). The basic requirement for HCM to work 
is that the proper elements -- the proper semimajor axis $a_{\rm P}$, proper eccentricity $e_{\rm P}$ and proper
inclination $i_{\rm P}$ -- are accurately determined.\footnote{The accuracy of proper elements is a measure of how 
constant the proper elements are on long time intervals. In practice, the accuracy is established from 
$\sim 10$-Myr long integrations, where the proper elements are computed for the same object in several shifted 
$\sim 5$-Myr intervals, and compared.} 

The proper elements for the known main belt population were calculated in 
P2. This work demonstrated that they are accurate almost everywhere in the main belt except for 
special locations corresponding to: (1) mean motion resonances with Jupiter and Mars, and (2) very large orbital 
inclinations ($\sin i_{\rm P}>0.3$ or $i_{\rm P}>17.5^\circ$). 

\begin{figure}
\epsscale{0.7}
\plotone{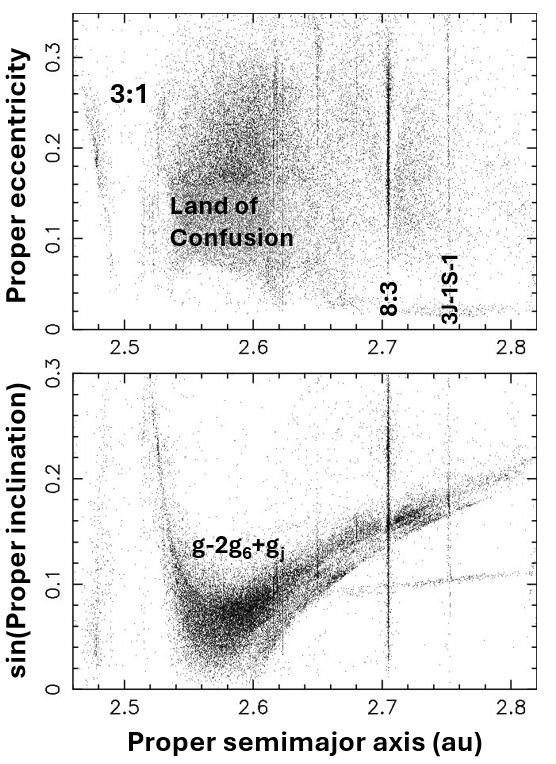}
\caption{The proper orbits of main belt asteroids with large errors, $d>150$ m/s, where $d$ is a standard metric defined 
from proper elements in Eq. (1) in P2. The $\checkmark$-shaped region in the bottom panel follows the location of 
secular resonances $g-2g_6+g_5$ and $g-2g_6+g_7$. We find that uncertainties in $e_{\rm P}$, as reported in P2, dominate 
the contribution in problematic cases. Indeed, the distribution of orbits in $e_{\rm P}$ in the top panel shows little 
structure, illustrating the difficulty of identifying asteroid families in this region.}
\label{error}
\end{figure}

In addition, there is a prominent $\checkmark$-shaped region in $(a_{\rm P},i_{\rm P})$ in the middle 
asteroid belt ($2.5<a<2.82$~au), where the uncertainty of $e_{\rm P}$ is large (see Fig. 3b in P2). We reproduce 
this result in Fig. \ref{error}. In terms of the usual HCM metric, $d$ (see above and Eq. (1) in P2), the uncertainties 
in the problematic region correspond to $d>150$ m/s, which must affect our ability to detect asteroid families. 
We verified that the uncertainty in $e_{\rm P}$ is the main contributor. For example, when the contribution from the 
uncertainty in $e_{\rm P}$ is omitted from the expression for $d$, and $d$ is appropriately rescaled, the 
$\checkmark$-shaped region practically disappears.

This motivates the work described here. First, we would like to understand the reasons behind the large uncertainty in 
$e_{\rm P}$ in the LoC region. Second, we ask whether an alternative method could be adopted to compute a more accurate 
estimate of $e_{\rm P}$. Third, because no method can reliably determine $e_{\rm P}$ in the presence of stochastic 
eccentricity variations in the LoC region, we investigate how these variations affect the detection of asteroid families.

The paper is structured as follows. In Section 2, we compute the locations of the $g-2g_6+g_j$ resonances and show that they
overlap, thereby producing stochastic eccentricity variations. In Section 3, we generate synthetic families in the LoC 
region, allow them to evolve for up to 1 Gyr, and compute the standard proper elements for each case. This helps us determine 
the extent of the LoC region where the computation of $e_{\rm P}$ fails and old asteroid families are unlikely to appear 
as concentrations in $e_{\rm P}$. In Section 4, we discuss the effect of the LoC on nearby asteroid families. 
As family members drift because of the Yarkovsky effect (Bottke et al. 2006, Vokrouhlick\'y et al. 2015), they can enter the 
LoC where their proper eccentricities become dispersed. This effectively truncates known families at the edge 
of the LoC region. A prime example of this effect is the Gefion family. Our conclusions are given in Section 5. 
 
\section{Land of Confusion}

\begin{figure}
\epsscale{0.8}
\plotone{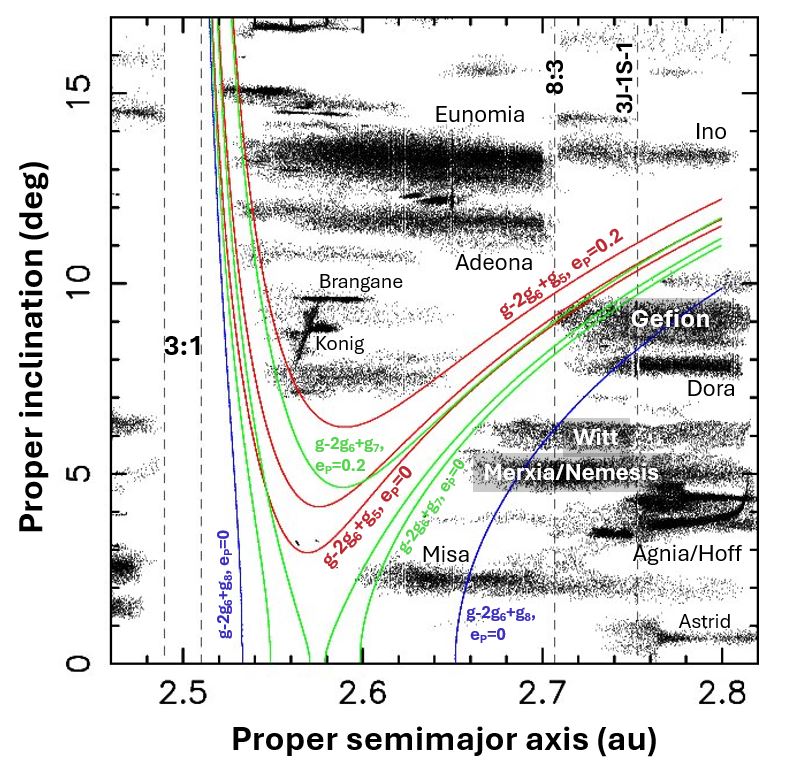}
\caption{Known asteroid families (black dots; Nesvorn\'y 2026) and resonances (lines) in the middle asteroid belt. 
The vertical dashed lines indicate the mean motion resonances: 3:1 at 2.5 au, 8:3 at 2.707 au and three-body 3J-1S-1 at 2.753 au.
The width of the 3:1 resonance depends on eccentricity; here, a full width of 0.2 au approximately corresponds to 
$e_{\rm P}=0.15$. Several secular resonances are plotted: 
$g-2g_6+g_5$ for $e_{\rm P}=0$, 0.1 and 0.2 (red lines; from bottom to top),  
$g-2g_6+g_7$ for $e_{\rm P}=0$, 0.1 and 0.2 (green lines; from bottom to top),
$g-2g_6+g_8$ for $e_{\rm P}=0$ (blue lines).}
\label{loc1}
\end{figure}

The known asteroid families in the low-$i$ part of the middle asteroid belt ($2.5<a_{\rm P}<2.82$ au,
$i_{\rm P} <17.5^\circ$ or $\sin i_{\rm P}<0.3$; Nesvorn\'y 2026) are shown in Figure \ref{loc1}. The families avoid the 3:1 
resonance at $2.5$ au and its immediate neighborhood, where the orbits are chaotic (Wisdom 1982), as well as the 
$\checkmark$-shaped region centered at $a_{\rm P} \sim 2.58$ au and $i_{\rm P} \sim 5^\circ$. We suspect that this pattern 
is caused by the presence of $g-2g_6+g_j$ resonances in this region. 

To determine the location of the secular resonances, we first calculate the $g$ 
frequency as a function of $a_{\rm P}$, $e_{\rm P}$ and $i_{\rm P}$. We do this using the analytic theory developed by Milani 
\& Kne\v{z}evi\'c (1992). To visualize the dependence on $e_{\rm P}$, the $g$ frequency is computed on a grid of 
$(a_{\rm P},i_{\rm P})$ for $e_{\rm P}=0$, 0.1 and 0.2. We subsequently adopt $g_5=4.257$ arcsec/yr, $g_6=28.246$ arcsec/yr, 
$g_7=3.087$ arcsec/yr and $g_8=0.672$ arcsec/yr, and interpolate to identify the values of $(a_{\rm P},i_{\rm P})$ where 
$g(a_{\rm P},i_{\rm P}; e_{\rm P})=2 g_6 - g_j$ with $j=5$, 7 and 8. These curves define the centers of the secular 
resonances shown in Fig. \ref{loc1}. 

The secular resonances are expected to span a certain range around the lines shown in Fig. \ref{loc1} (Milani 
\& Kne\v{z}evi\'c 1992). Given that several resonances lie close to one another, they may interfere (overlap) with 
each other, but this is not something that can be easily tested by analytical methods (e.g., see \v{S}idlichovsk\'y 1990). 
Instead, we investigate this issue using numerical methods. 

\begin{figure}
\epsscale{0.6}
\plotone{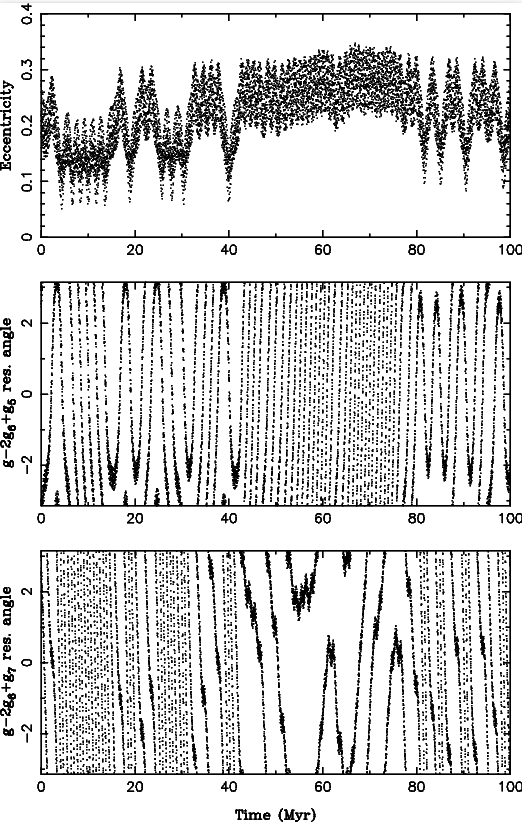}
\caption{The orbital eccentricity of (5) Astraea (top panel) shows large oscillations caused by its interaction with the secular 
resonances $g-2g_6+g_5$ (the resonant angle of which is shown in the middle panel) and $g-2g_6+g_7$ (bottom panel). The middle 
and bottom panels show the corresponding resonant angles, where $g$ is the apsidal precession frequency of Astraea and $g_5$, $g_6$, and $g_7$ are the apsidal precession frequencies of Jupiter, Saturn, and Uranus, respectively.}
\label{astraea}
\end{figure}

An example of the orbital behavior of asteroids in the LoC region is shown in Fig. \ref{astraea}. The current orbit 
of (5) Astraea with $a=2.577$ au, $e=0.187$ and $i=5.36^\circ$ lies within the LoC. An $N$-body
integration shows that its orbit is affected by $g-2g_6+g_5$ and $g-2g_6+g_7$ resonances (Fig. \ref{astraea}). 
The resonant angles of $g-2g_6+g_5$ and $g-2g_6+g_7$ intermittently librate; the $g-2g_6+g_5$ libration is found for 
$t<40$ Myr, while the $g-2g_6+g_7$ libration is seen for $40<t<80$ Myr. This indicates that the orbit is chaotic. 
The orbital eccentricity of (5) Astraea 
shows very large oscillations ($0.05<e<0.35$) and randomly switches between low ($0.05<e<0.2$), intermediate 
($0.05<e<0.32$; {the same lower limit as for the low-$e$ regime but higher mean}), 
and high eccentricity regimes ($0.2<e<0.35$). This behavior is clearly dictated by the overlapping $g-2g_6+g_5$ 
and $g-2g_6+g_7$ resonances. 

In such a situation, it is impossible to define
a proper eccentricity that would remain even approximately constant over long time intervals. Consequently, the  
$g-2g_6+g_j$ resonances compromise our ability to identify asteroid families in the LoC region. 
Milani \& Kne\v{z}evi\'c (1994) illustrated the chaotic dynamics in the LoC for asteroid (214) Aschera. 
They already suggested that the identification of asteroid families in some neighborhood of the 
$g-2g_6+g_5$ resonance may be impossible.  

This raises the question of how many families we may be missing. As a simple estimate, consider that there are 88 known 
families and $\simeq 4.3\times 10^5$ known asteroids in the middle main belt with $\sin i < 0.3$ (Nesvorn\'y 2026),
and that about one-fifth of these asteroids have orbits in the LoC. Using an order-of-magnitude scaling argument, 
we estimate that $\sim 88/5 =17.6$ families should have been found in the LoC region, if $e_{\rm P}$ could be 
determined accurately.
For comparison, only three compact and young families have been found there: the (18777) Hobson family 
(66 members, $t_{\rm age} \simeq 2$ Myr), the (103022) 1999 XU109 family (7 members, 
$t_{\rm age} \simeq 3$ Myr), and the (267333) 2001 UZ193 family (3 members, $t_{\rm age} \simeq 1.5$ Myr). 
The detection of these families is clearly facilitated by their recent formation. As shown in Section 3, 
$e_{\rm P}$ remains relatively constant over Myr timescales. These young families therefore remained sufficiently 
compact in $(a_{\rm P},e_{\rm P},i_{\rm P})$ to stand out from the background and be detectable. In summary, we may 
be missing $\sim 15$ asteroid families in the LoC.       

\section{Synthetic families}   

\begin{figure}
\epsscale{1.0}
\plotone{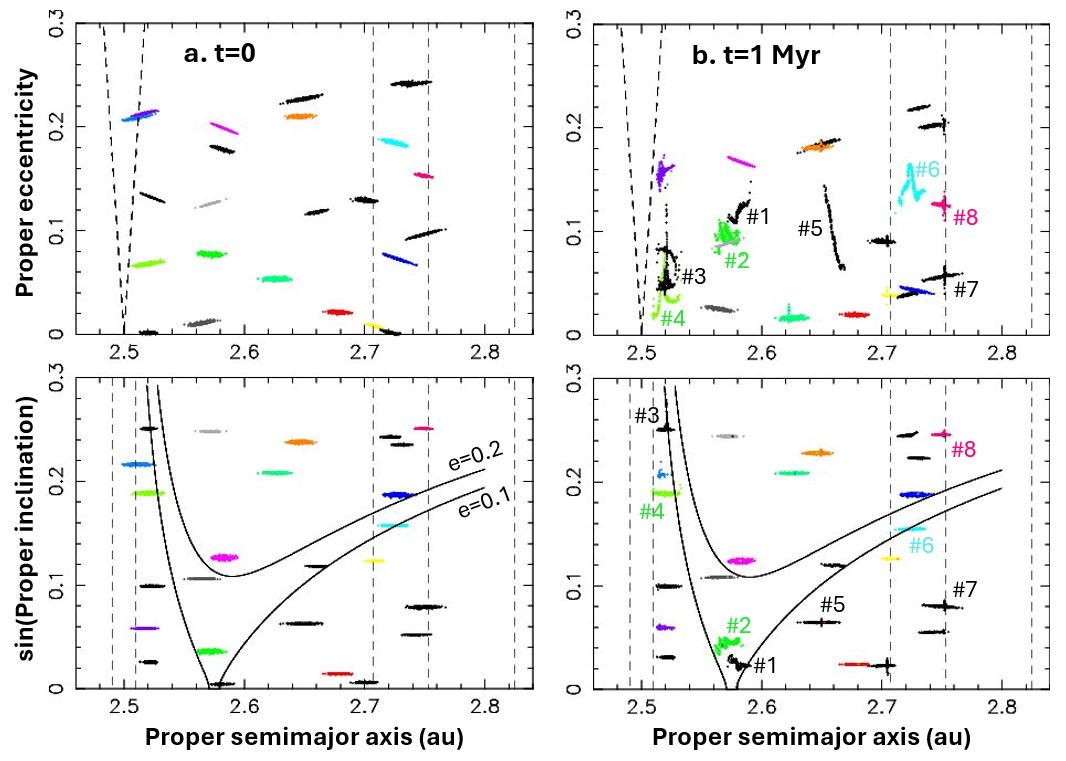}
\caption{The osculating orbital elements of the 25 synthetic families created in the middle main belt ($2.51<a<2.75$ 
au, $e<0.25$, $\sin i < 0.26$ or $i<15^\circ$; left panels). In the right panels, the families are assumed to have  
formed 1 Myr ago. The proper elements of all members were computed using the method described in P2. Each family is 
represented by a different color. The two solid lines in the bottom panels show the location of the $g-2g_6+g_5$ 
resonance for $e=0.1$ (bottom line) and $e=0.2$ (top line).}
\label{fam1}
\end{figure}

To test how these issues affect the detection of asteroid families, we created 
25 synthetic families in the middle main belt ($2.51<a<2.75$ au, $e<0.25$, $\sin i <0.26$ or $i<15^\circ$). 
Each family initially consisted of 300 fragments. The ejection speeds of the fragments were randomly drawn 
from a Maxwellian distribution with standard deviation $\sigma_{\rm eje}$.  Different values in the range 
$10<\sigma_{\rm eje}<30$ m/s were used for {individual families}. The true anomaly and argument of perihelion of 
each parent body were selected randomly between $0^\circ$ and $360^\circ$. Figure \ref{fam1}a shows the 
initial orbits of all fragments, 7,500 in total.

All orbits were integrated for 1 Gyr with the \texttt{swift\_{}rmvs4} integrator (Levison et al. 1994) 
along with the eight planets. Two different integrations were performed. In the first, bodies were given 
{uniformly random} Yarkovsky drift rates between $-2\times10^{-4}$ au/Myr and $2\times10^{-4}$ au/Myr, approximately 
corresponding to diameter $D=1$ km asteroids (Bottke et al. 2006, Vokrouhlick\'y et al. 2015). In the second, 
the Yarkovsky effect was ignored. The latter simulation is applicable to very large asteroids ($D>10$ km) 
and/or bodies with obliquities $\theta \sim 90^\circ$. These tests were not intended to realistically model 
the orbital dynamics of individual asteroids over long timescales, which can become complex because of 
obliquity changes caused by collisions and the Yarkovsky–O'Keefe–Radzievskii–Paddack (YORP) (e.g., Bottke et al. 
2006, Vokrouhlick\'y et al. 2015). Instead, our aim was to approximately characterize the range of possible 
orbital histories. Each integration was distributed over 250 Athena cores on the NASA supercomputer, {with each 
core following 8 planets and 30 fragments.}

The orbital elements of the model asteroids and planets were extracted at $t_{\rm age}=1$ Myr, 10 Myr, 100 Myr, 
and 1 Gyr. They were used as the initial conditions for computing the proper elements of the asteroids. The main 
idea behind these tests was to mimic families formed at different times in the past. We investigated 
whether these families would be identified as clusters in $(a_{\rm P},e_{\rm P},i_{\rm P})$, and how the chances 
of their detection depend on where and when they formed.

The proper elements were calculated using the method described in P2. We integrated the orbits extracted at $t_{\rm age}$ 
backward in time to $t_{\rm age}-10$ Myr. A symplectic corrector was applied to compensate for high-frequency noise terms 
(Wisdom 2006). The orbital elements were recorded in double precision every 600 years, yielding a total of 16,666 
outputs per orbit. Next, we applied the Frequency Modified Fourier Transform (FMFT; \v{S}idlichovsk\'y \& Nesvorn\'y 
1996, Laskar 1993) to obtain a Fourier decomposition of each signal. For the proper eccentricity, we used 
the complex variable $x(t) + \iota y(t)$ with $x=e\cos(\varpi)$ and $y=e\sin (\varpi)$. For the proper inclination, 
we used $x=\sin(i)\cos(\Omega)$ and $y=\sin(i) \sin (\Omega)$, where $\varpi$ and $\Omega$ are the perihelion and nodal 
longitudes, respectively. FMFT was first applied to the planetary 
orbits to obtain the planetary frequencies $g_j$ and $s_j$, which govern the perihelion and nodal evolution of the 
planets, respectively. We identified the forced terms associated with these frequencies in the Fourier 
decomposition of each asteroid's orbit and subtracted them from $x(t) + \iota y(t)$. The proper 
elements were then obtained by computing the mean of $\sqrt{x(t)^2+y(t)^2}$, with the forced terms removed, 
over a 5-Myr interval. This procedure defined the proper eccentricity $e_{\rm P}$ and proper inclination 
$i_{\rm P}$. Following Kne\v{z}evi\'c \& Milani (2000), the proper semimajor axis was computed as the mean value of 
the osculating semimajor axis over the same interval. 

\begin{figure}
\epsscale{1.0}
\plotone{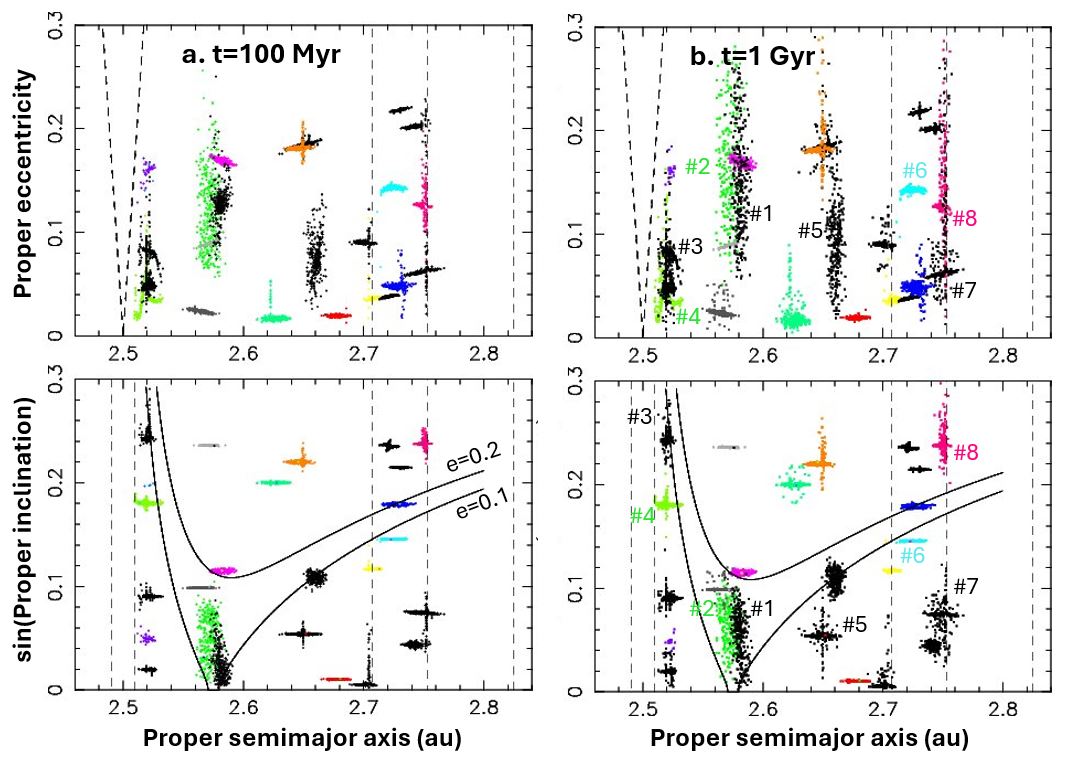}
\caption{
The proper orbital elements of the 25 synthetic families. The families are assumed to have formed 100 Myr ago
(left panels) and 1 Gyr ago (right panels).  The proper elements for all their members were computed using the 
method described in P2. The Yarkovsky 
effect was ignored. Each family is represented by a different color. The two solid lines in the bottom panels show 
the location of the $g-2g_6+g_5$ resonance for $e_{\rm P}=0.1$ (bottom line) and $e_{\rm P}=0.2$ (top line).}
\label{fam2}
\end{figure}

We first discuss the results without the Yarkovsky drift. Figures \ref{fam1}b and \ref{fam2} show the synthetic 
families for $t_{\rm age}=1$ Myr, 100 Myr, and 1 Gyr. The results for $t_{\rm age}=10$ Myr are intermediate between 
those for $t_{\rm age}=1$ Myr and $t_{\rm age}=100$ Myr and are not shown for brevity. For $t_{\rm age}=1$ Myr, the 
synthetic families remain well clustered in $a_{\rm P}$ and $i_{\rm P}$. Two families in the LoC, labeled \#1 and \#2 
in Fig. \ref{fam1}b, become slightly dispersed in $i_{\rm P}$, probably because of the presence of additional secular
resonances in this region (e.g., $z_1=g+s-g_6-s_6$ and $g+s-g_5-s_7$; Milani \& Kne\v{z}evi\'c 1992). 

Many of the LoC families, including \#1 and \#2, and the additional cases labeled \#3 to \#6 in Fig. 
\ref{fam1}b, become substantially stretched in $e_{\rm P}$. This outcome is a consequence of the $g-2g_6+g_5$ and 
$g-2g_6+g_7$ resonances (Fig. \ref{astraea}). A good example of this effect can be found in Family \#5. Its 
members span $e_{\rm P} \simeq 0.07$ to 0.14 in Fig. \ref{fam1}b, with a clear correlation between $a_{\rm P}$ 
and $e_{\rm P}$. {Whereas the spread of $e_{\rm P}$ in general diminishes the likelihood of family 
idetification, the correlation between $a_{\rm P}$ and $e_{\rm P}$ helps. For example,   
if a LoC family is initially compact in $a_{\rm P}$, it should remain compact in $e_{\rm P}$ as well, at 
least over $t_{\rm age} \sim 1$~Myr.} This analysis therefore explains the detection of three known asteroid 
families in the LoC, namely those associated with (18777) Hobson, (103022) 1999 XU109, and (267333) 2001 UZ193. 
All three are young enough ($t_{\rm age} \sim 3$ Myr) and remained sufficiently compact to stand out from the 
background. 

The situation changes dramatically for $t_{\rm age}=100$ Myr and 1 Gyr (see Fig. \ref{fam2} for the case without 
Yarkovsky drift and Fig. \ref{fam3} for the case with drift). Without drift, all families remain relatively 
compact in the proper semimajor axis (Fig. \ref{fam2}). Away from the LoC region, where both $e_{\rm P}$ 
and $i_{\rm P}$ are relatively well defined, these families should have good chances to be identified even 
for $t_{\rm age}=1$~Gyr (Fig. \ref{fam2}b).\footnote{The proper eccentricity and proper inclination of bodies 
in mean motion resonances can change over time. For example, this occurs in the 3J-1S-1 three-body 
resonance at 2.753 au -- see families \#7 and \#8 in Fig. \ref{fam2}. 
Although this may affect the identification of family members within the resonances, the 
remaining members of the family are unaffected and should be identifiable.}

In the LoC region, however, where the proper eccentricity is poorly defined (families \#1 to \#6 in Fig. \ref{fam2}), 
and to a lesser extent the proper inclination is also unstable (families \#1 and \#2), the likelihood of 
identifying families decreases. For example, for the two low-inclination LoC families labeled as \#1 and \#2, 
$\sin i_{\rm P}$ becomes dispersed over an interval of 0.1 by $t_{\rm age}=100$ Myr. In addition, the proper 
eccentricities change by up to 0.1 for $t_{\rm age}=100$ Myr and up to 0.2 for $t_{\rm age}=1$~Gyr. 
These families would not be identified by the HCM in 3D proper element space because they would no longer 
stand out from the background. 
Cases like family \#6 in Fig. \ref{fam2}, for which the $\sin i_{\rm P}$ distribution remains relatively 
narrow but the $e_{\rm P}$ distribution does not, would also be difficult to identify because all three proper 
elements generally need to be well defined for the HCM to work.   

The Yarkovsky effect has major implications for these considerations (Fig. \ref{fam3}). Recall that in a separate set 
of integrations all tested bodies were assigned the Yarkovsky drift rates that approximately mimic the behavior 
of $D \simeq 1$-km asteroids with random obliquities. This produces a maximum semimajor-axis displacement of 0.02 au 
over 100 Myr and 0.2 au over 1 Gyr. At $t_{\rm age}=100$ Myr (Fig. \ref{fam3}a), semimajor axis drift causes all 
families to become more diffuse, but the results remain broadly similar to those without Yarkovsky drift in 
Fig. \ref{fam2}a. The LoC families \#1 to \#6 would not be identified due to their large dispersion in 
$e_{\rm P}$ and, in some cases, $i_{\rm P}$.\footnote{We tested this in more detail for the synthetic family \#5. 
The family was lifted from Fig. 6 and placed in the main belt background. We then tried and failed to identify 
it with the 3D HCM at any cutoff.}

At $t_{\rm age}=1$ Gyr, the semimajor axis displacement of $D \simeq 1$-km asteroids is comparable to the width of
the middle belt, and all families become substantially stretched in $a_{\rm P}$ (Fig. \ref{fam3}b). Many family 
members invade the LoC region and undergo large changes in $e_{\rm P}$ (and $i_{\rm P}$) as well. It is difficult 
to imagine that such Gyr-old asteroid families could be detected if they only had $\sim 1$ km members. In reality, 
however, the large and old families detected in the middle belt (e.g., Nesvorn\'y 2026), and elsewhere, also contain 
many members with $D \gtrsim 10$ km. These larger asteroids are less susceptible to the 
Yarkovsky effect and remain closer to their original orbits. Note that Milani et al. (2014) took advantage of this 
effect by first identifying a core of each family composed of large members; the smaller members were 
subsequently attached to the core.

\section{Gefion family}

Up to this point, we have focused primarily on the fate of asteroid families that 
formed in the LoC region. Here we expand our investigation to consider families that formed outside the LoC region 
and subsequently evolved into it because of Yarkovsky drift. 
We use the Gefion family as an illustrative example (Fig. \ref{gef1}), although 
other nearby families, such as Misa, Dora, Merxia, Nemesis, and Witt (Fig. \ref{loc1}), 
are affected by the LoC region as well.  

The Gefion family is one of the classical families, having been known since at least the work of 
Zappal\`a et al. (1990).  In 1990, it had 22 known members. In the most recent analysis, the Gefion family 
contains more than 4,800 members. Given its estimated age of $t_{\rm age} \sim 500$ Myr, spectral properties similar 
to those of L chondrite meteorites, and the super-catastrophic nature of the family-forming impact, which presumably 
produced many small fragments, the Gefion family has been proposed as a possible source of the fossil L chondrite 
meteorites (Nesvorn\'y et al. 2009, Schmitz et al. 1997, McGraw et al. 2025). It may also contribute 
to the shocked L-chondrites that reach Earth today (hereafter the {\it modern} meteorites). 

Recently, Marsset et al. (2024) proposed that the Massalia family in the inner main belt may be a better source of modern 
L-chondrites, given its location near the 3:1 mean motion resonance with Jupiter at 2.5 au. 
This resonance is known to produce relatively high terrestrial impact probabilities and impactor orbits that more 
closely match the orbital distribution inferred from known meteorite falls (\texttt{https://www.meteoriteorbits.info/}). 
The Gefion family was disfavored by Marsset et al. (2024) for several reasons, including the argument that its meteoroids 
could not plausibly evolve from the observed Gefion family location at $\sim 2.7$-2.8 au to the 3:1 resonance at 2.5 au, 
because they would likely be disrupted by collisions during transit. In addition, if they escaped through the 5:2 
mean motion resonance with Jupiter at 2.82 au, the resulting meteorites would have orbital properties  
discordant with those of known meteorite falls. 

While we do not intend to address the proposed arguments in detail in this work, we demonstrate that Gefion 
family asteroids as large as $D \sim 1$ km could have drifted from $a \geq 2.7$ au to $\sim 2.5$ au in 500 Myr. 
This migration would place them near the boundary of the 3:1 resonance today.\footnote{For reference, the mean 
collisional lifetime of $\sim$km-scale main belt asteroids is $\sim 500$ Myr (Bottke et al. 2005). These bodies 
therefore have a good chance of surviving collisions over the age of the Gefion family.} These 
bodies are not identified as the Gefion family members because of the problems associated with defining  
proper eccentricities in the LoC region ($2.5<a_{\rm P}<2.7$ au; Sections 2 and 3). Secondary 
breakups of these asteroids near the 3:1 resonance could produce meter-scale meteoroids that would then escape 
through the 3:1 resonance and generate modern meteorite falls with the observed orbits.

Figure \ref{gef1} shows the identified members of the Gefion family (Nesvorn\'y 2026). The member orbits have 
$2.7<a_{\rm P}<2.81$ au, spanning the interval between the 5:2 and 8:3 mean motion resonances with Jupiter. They have moderate
eccentricities ($e_{\rm P} = 0.1$-0.15) and moderate inclinations ($\sin i_{\rm P} \simeq 0.16$ or $i_{\rm P} \simeq 9.2^\circ$). 
Here we point out that the Gefion family, as identified in Nesvorn\'y (2026), appears 
to be truncated near the 8:3 resonance at 2.707 au, where it is simultaneously intersected by both the $g-2g_6+g_5$ and 
$g-2g_6+g_7$ resonances (Fig. \ref{gef1}). Based on the analysis presented in the previous sections, we anticipate 
that these resonances would scramble the $e_{\rm P}$ values of drifting bodies, rendering proper eccentricity useless 
as means to determine family membership. We therefore hypothesize that the Gefion family extends below 2.7 au, possibly 
all the way the 3:1 resonance at 2.5 au. 

To support this hypothesis, we simulated the evolution of synthetic Gefion family members over 500 Myr. We first created 
a synthetic family centered on (1272) Gefion (Fig. \ref{gef2}a). The individual fragments, 10,000 in total, were 
assigned ejection velocities drawn from a Maxwellian distribution with a mean ejection speed of  
$\langle v_{\rm ej} \rangle = 40 \times (5\;{\rm km}/D)$ m/s (Nesvorn\'y et al. 2009). 
Each body was randomly assigned a negative Yarkovsky drift rate between 
${\rm d}a/{\rm d}t = -2 \times 10^{-4}\times (1\ {\rm km}/D)$ au/Myr and 0. The adopted drift rates were negative 
because we were interested in asteroids drifting inward into the LoC region. 
To move from 2.7 au to 2.5 au in $\sim 500$ Myr, bodies must drift at the rate of $0.2/500 = 4 \times 10^{-4}$ au/Myr. 
This value corresponds to an asteroid size of $D \sim 0.5$ km. Bodies with $D \lesssim 0.5$ km could therefore 
have reached the boundary of the 3:1 resonance, whereas bodies with $D>0.5$ km would not have had time to reach it, 
at least with the nominal Yarkovsky drift rates adopted here. We therefore analyze a subset of the simulated bodies 
with $D \sim 0.5$ km.    

Figure \ref{gef2}b shows the distribution of proper orbits at $t=500$ Myr. The results are clear: the portion of 
the Gefion family below 2.7 au becomes so dispersed in $e_{\rm P}$ that no concentration  
$e_{\rm P}=0.1$-0.15 can be recognized. Upon closer inspection of the simulation results, we find that bodies drifting 
into the $g-2g_6+g_5$ and $g-2g_6+g_7$ resonances near 2.7 au become rapidly dispersed in $e_{\rm P}$. Some evolve
toward larger eccentricities, approximately following one of the secular resonances, whereas most pass through 
and interact with both resonances, ending up with $a_{\rm P}<2.7$ au and $0<e_{\rm P}<0.3$. The proper eccentricity 
remains approximately constant during the subsequent evolution because Gefion's $\sin i_{\rm P} \sim 0.15$ places 
the orbits of its members above the LoC region ($\sin i_{\rm P} < 0.1$ for $2.55<a_{\rm P}<2.65$ au). Figure \ref{gef2}b 
also shows that many $D \sim 0.5$ km Gefion family asteroids reach the border of the 3:1 resonance.

Because the drifting bodies approximately retain $\sin i_{\rm P} \simeq 0.16$ ($i_{\rm P} \simeq 9^\circ$) in Fig. \ref{gef2}b, 
these results raise the question of whether Gefion family asteroids below 2.7 au could be identified using 
$a_{\rm P}$ and $i_{\rm P}$ alone, without considering $e_{\rm P}$. To test this possibility, we selected all objects 
in the proper element catalog with $2.46<a_{\rm P}<2.84$ au and $8.5^\circ < i_{\rm P} < 9.5^\circ$. This restricted our 
sample to a narrow inclination band centered on known Gefion family members (Fig. \ref{gef1}). 
Figure \ref{gef3} then shows the absolute magnitude distribution of the selected bodies as a function of the proper 
semimajor axis. The red line is the V-shaped envelope of the Gefion family, as defined by Yarkovsky drift (e.g., Bottke et al. 
2006; Vokrouhlick\'y et al. 2015). The V-shaped distribution in $(a_{\rm P},H)$ is expected because smaller family members 
drift faster and therefore travel farther in semimajor axis. {The envelope shown in Figure \ref{gef3} was taken 
from Nesvorn\'y (2026) and represents the best fit to the Gefion family members identified for $a_{\rm P}>2.7$ au
(Fig. 8C).}

{Here we extend the V-shaped envelope into the LoC region and find that it appears to continue down to at least 
$a \simeq 2.65$ au. Note that the correspondence between the envelope and selected asteroids is not
expected to be perfect. In Fig. 8C, there are some bodies below the nominal best-fit envelope, but this is 
expected as these relatively large bodies are often identified as (color, albedo or spectroscopic) interlopers 
(Nesvorn\'y et al. 2015). Also, the density transition at the envelope line is not expected to be razor thin, because 
many dynamical and other phenomena act to smear it (e.g., ejection velocities, secondary collisions, interaction 
with weak resonances). See Nesvorn\'y et al. (2015) for a more detailed discussion of V-envelope fitting.} 

{Figure 10 extends the nominal envelope from Fig. 8C to $a<2.7$ au and compares it with the distribution of bodies 
in the selected inclination band (many of which are not expected to be related to Gefion). We note that the change 
in the number density near $H=16$ mag in Fig. 10 roughly follows the red line for $2.6<a<2.7$ au. This implies that the 
Gefion family does not end at 2.7 au as Fig. 8C might suggest; the family clearly continues down to at least 
$a \simeq 2.6$ au.\footnote{We performed several additional tests to address the statistical significance of this result. 
For example, 
we divided the distribution of bodies shown in Fig. \ref{gef3} into bins in $a_{\rm P}$ and identified the critical 
absolute magnitude $H^*(a_{\rm P})$ above which the number of bodies increases sharply as a function of $a_{\rm P}$. 
The procedure was automated such that $H^*(a_{\rm P})$ corresponds to the largest number density gradient. 
It was applied to the distribution shown in Fig. \ref{gef3} and also to control samples obtained by scrambling the 
semimajor axes values of bodies with $a_{\rm P}<2.7$ au. We then established that the $H^*(a_{\rm P})$ dependence 
obtained from the original distribution is inconsistent with those of the scrambled control samples, clearly indicating 
a statistically significant correlation between $H^*$ and $a_{\rm P}$ for $a_{\rm P}>2.6$ au. Moreover, we found that
these tests produced consistent results: the critical $H$ magnitudes closely matched those expected from the V-shaped 
envelope shown in Fig. \ref{gef3}, independently of $a_{\rm P}$.}  
This, together with the numerical simulations presented in Fig. 9, suggests that the Gefion family 
probably extends all the way to 2.5 au. We therefore infer that Gefion family members as bright as $H \sim 18$ may 
currently be located near the boundary of the 3:1 resonance. Assuming an albedo of $p_{\rm V}=0.2$, appropriate for Gefion 
family asteroids (Masiero et al. 2015), this corresponds to bodies with $D \simeq 0.75$ km, which is broadly consistent 
with our expectations based on the nominal Yarkovsky drift rates and the family age of $t_{\rm age} \sim 500$ Myr 
(Fig.~\ref{gef2}). Collisional breakups of sub-km Gefion family asteroids near the 3:1 resonance should produce 
meteorite orbits similar to those inferred from actual L chondrite meteorite falls. Future work should address 
additional effects required for a more rigorous comparison between dynamical models and meteorite fall observations 
(e.g., the atmospheric survival of meteorites favors those with lower impact speeds or lower inclinations).} 

\section{Conclusions} 

The main conclusions of this work can be summarized as follows:
\begin{enumerate}
\item Due to the effects of overlapping secular resonances $g-2g_6+g_5$ and $g-2g_6+g_7$, and the ensuing orbital 
stochasticity, the proper eccentricity cannot be reliably defined for asteroid orbits with $2.5<a<2.7$ au and $i\lesssim10^\circ$ 
(the ``Land of Confusion'' or the LoC).
\item Old asteroid families ($t_{\rm age}>10$ Myr) in the LoC region cannot be identified as clusters in $e_{\rm P}$. 
By scaling from the family population elsewhere in the middle belt, we estimate that approximately $15$ asteroid families 
may be missing from the LoC.
\item The cataloged Gefion, Misa, Dora, Merxia, Nemesis, and Witt families, identified as HCM clusters in 
$(a_{\rm P},e_{\rm P},i_{\rm P})$, appear to be truncated at the border of the LoC region. Because proper eccentricities 
are not well defined there, it is difficult to trace these families into the LoC region.
\item In the specific case of the Gefion family, we find evidence that the family extends into the LoC region. Sub-km 
Gefion family members may have drifted inward as far as the 3:1 resonance at 2.5 au, where they are located today. 
\item The LoC region, which borders the 3:1 resonance, could be an important source of terrestrial 
impactors and meteorites.   
\end{enumerate}

\begin{figure}
\epsscale{1.0}
\plotone{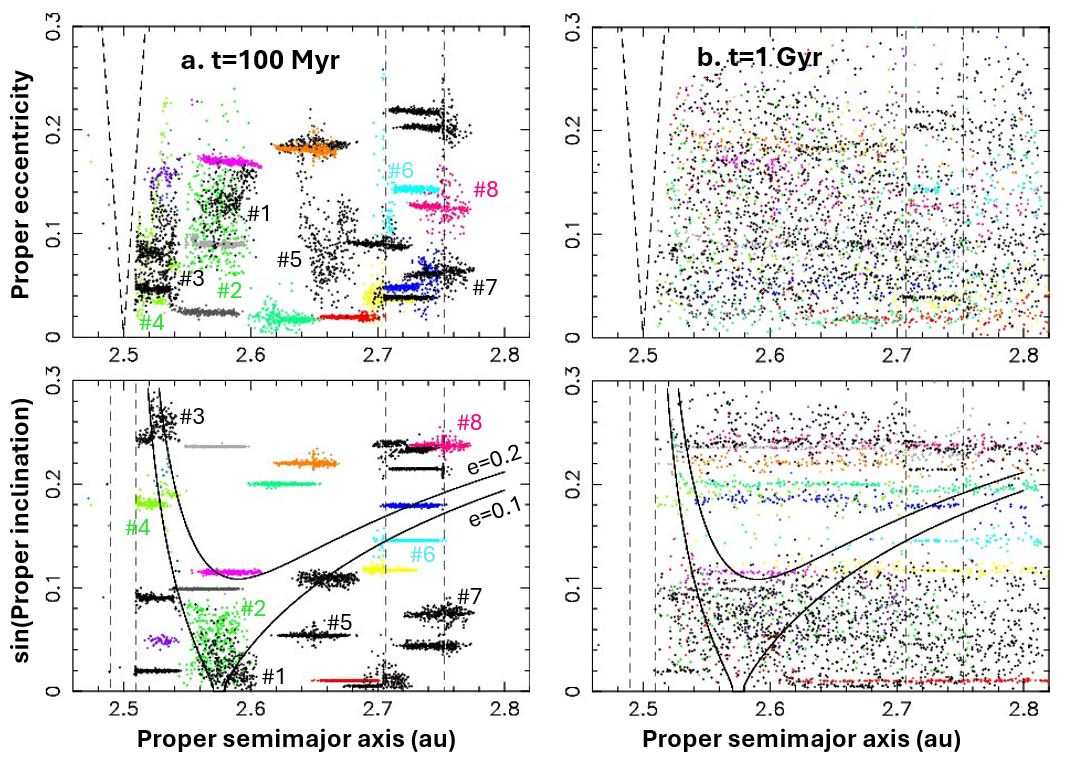}
\caption{The proper orbital elements of the 25 synthetic families. The families are assumed to have formed 100 Myr 
ago (left panels) and 1 Gyr ago (right panels). The proper elements for all their members were computed using the 
method described in P2.  The Yarkovsky 
drift was included for individual bodies (see Section 3). Each family is represented by a different color. The two 
lines in the bottom panel show the location of the $g-2g_6+g_5$ resonance for $e_{\rm P}=0.1$ (bottom line) and 
$e_{\rm P}=0.2$ (top line).}
\label{fam3}
\end{figure}

\begin{figure}
\epsscale{1.0}
\plotone{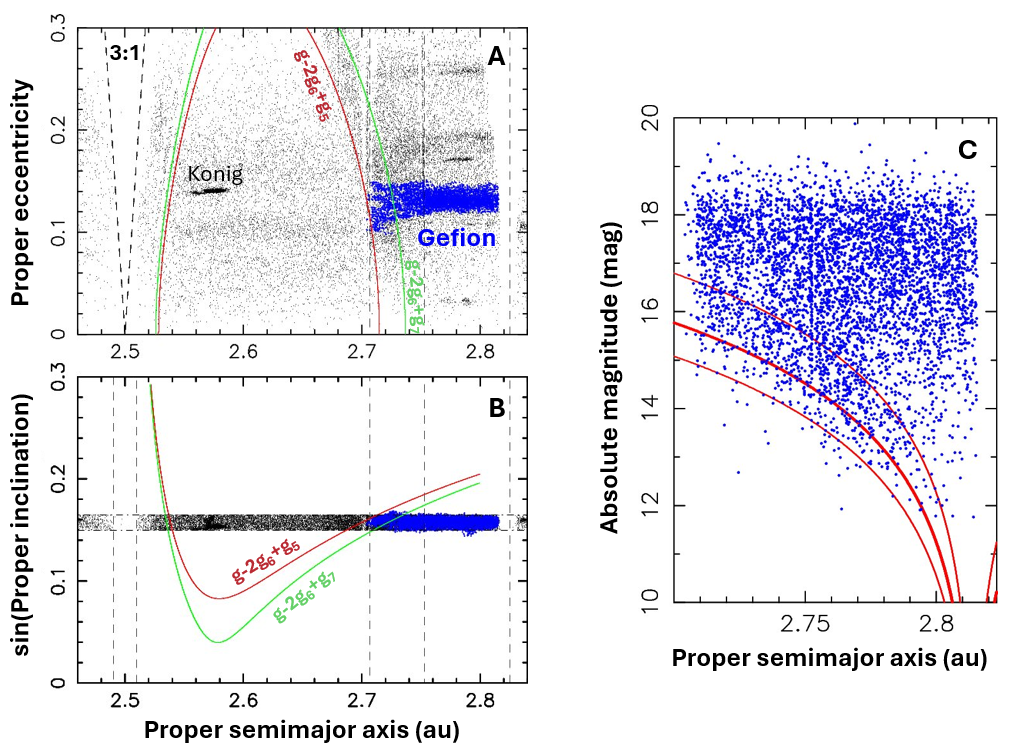}
\caption{Panels A and B: The Gefion family members identified using the HCM in $(a_{\rm P},e_{\rm P},i_{\rm P})$ (blue 
dots; Nesvorn\'y 2026). As motivated in Section 4, we also consider middle-belt asteroids with proper 
inclinations in a narrow band around the Gefion family ($8.5^\circ < i_{\rm P} < 9.5^\circ$, black dots).
The concentration of black dots near $a_{\rm P}=2.57$ au and $e_{\rm P}=0.14$ corresponds to the K\"onig  
family (dated by Bro\v{z} et al. (2024) to be $22 \pm 2$ Myr old). The solid lines indicate the locations of 
the secular resonances $g-2g_6+g_5$ and $g-2g_6+g_7$. They are shown here for $e_{\rm P}=0.13$, as appropriate 
for the Gefion family. {Panel C: The V-shape of the Gefion family in $(a_{\rm P},H)$. The thick red line is the 
best-fit envelope from Nesvorn\'y (2026); the two thin lines show generous uncertainty limits.}}
\label{gef1}
\end{figure}

\begin{figure}
\epsscale{1.0}
\plotone{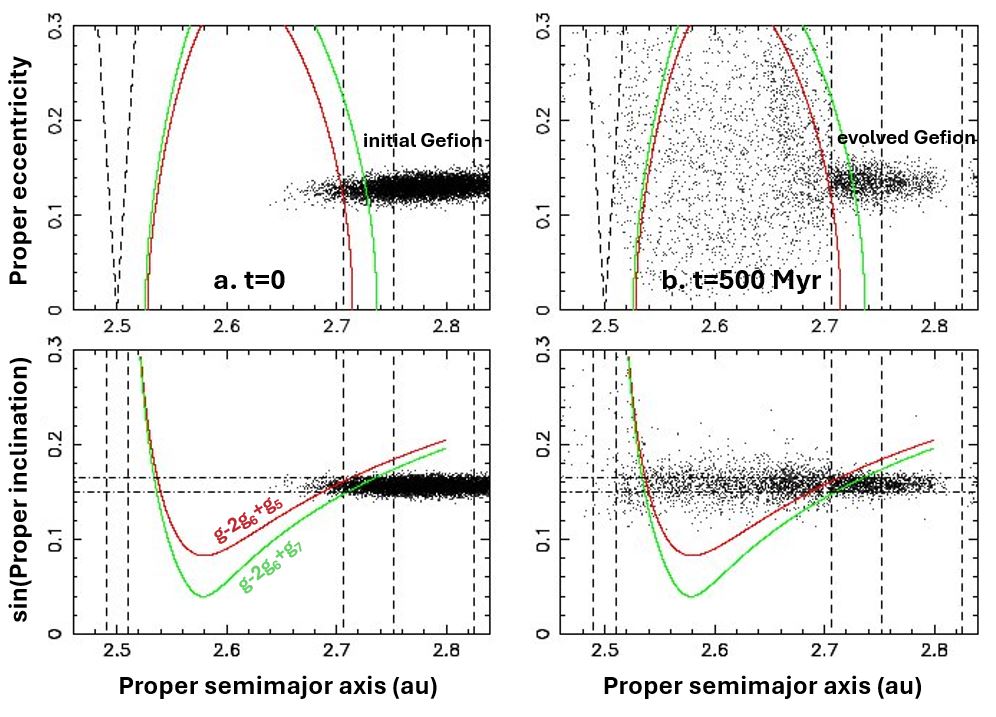}
\caption{The dynamical evolution of sub-km Gefion family asteroids. The initial orbits are shown 
in the left panels. The right panels show the proper orbits for $t=500$ Myr after the formation of the Gefion family.   
We computed a proxy for the proper elements by calculating the average values of $a$, $e$ and $i$ over a 20-Myr 
long interval centered around $t=500$ Myr. The solid lines indicate the location of secular resonances 
$g-2g_6+g_5$ and $g-2g_6+g_7$ for $e_{\rm P}=0.13$.}
\label{gef2}
\end{figure}

\begin{figure}
\epsscale{0.8}
\plotone{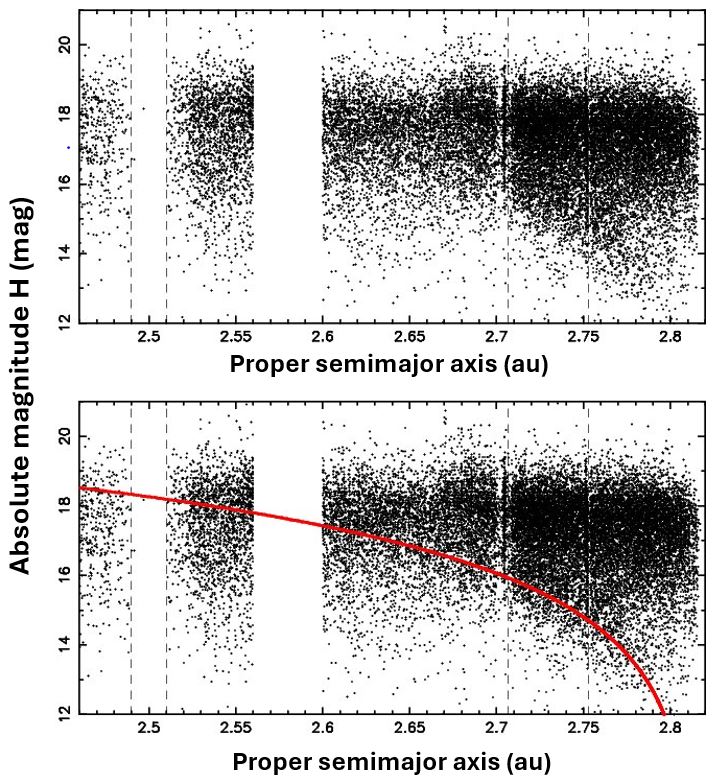}
\caption{The V-shaped envelope of the Gefion family. To track the Gefion family below 2.7 au, 
the plot shows the $(a_{\rm P},H)$ distribution of all main belt asteroids with $8.5^\circ < i_{\rm P} < 9.5^\circ$.
The red line in the bottom plot is the best-fit V-shaped envelope of the Gefion family for $a_{\rm P}>2.7$ au taken
from Nesvorn\'y (2026). We mask the semimajor axis interval $2.56<a_{\rm P}<2.6$ au, where the K\"{o}nig family 
would appear in the plot. The K\"{o}nig family is compact and does not interfere with the distributions shown 
here (Bro\v{z} et al. 2024).}
\label{gef3}
\end{figure}

{Our results could help to interpret the incompleteness trends discussed in Nesvorn\'y (2026; their Fig. 3).   
Because Yarkovsky drift rates are inversely proportional to asteroid diameters, ${\rm d}a/{\rm d}t \propto 1/D$, 
the results for $D \simeq 1$ km and $t_{\rm age}=100$ Myr in Fig. \ref{fam3}a can be regarded as a proxy for  
$D \simeq 10$ km and $t_{\rm age}=1$ Gyr. Based on the discussion in Section 3, we deduce that these large families 
with many $D \gtrsim 10$ km members would be identifiable, if they formed outside the LoC region, even if they 
formed several Gyrs ago. Indeed, there are approximately 20 known main belt families with inferred ages of 
$t_{\rm age}>1$ Gyr (Nesvorn\'y 2026). We therefore conclude that the detection of families {\it outside} the LoC 
region requires either that they be sufficiently young or that they contain a sufficiently ample population 
of large members capable of persisting as recognizable semimajor axis groups over long timescales.} 

\begin{acknowledgements}
The work of D.N. and W.F.B. was funded by the NASA Solar System Science program (PI Bottke). The work of DV was 
supported by the Czech Science Foundation (grant 25-16507S). We thank the anonymous reviewer for helpful comments.
\end{acknowledgements}

\clearpage

\clearpage


\clearpage

\clearpage

\clearpage

\clearpage

\clearpage





\clearpage

\clearpage

\clearpage

\end{document}